# Chatbot Capture: How Curiosity and IT Mindfulness Draw Decision Makers into Conversational Decision Aids

Sahar Babaei[a,*], Saeed Nosratabadi[a], Eric Walden[a]

[a]*Jerry S. Rawls College of Business, Texas Tech University, 703 Flint Ave, Lubbock, TX 79409, USA*

[*]Corresponding author. E-mail addresses: sababaei@ttu.edu (S. Babaei), snosrata@ttu.edu (S. Nosratabadi), eric.walden@ttu.edu (E. Walden)

## Abstract

Decision support systems help decision makers gather the information on which their choices rest. Conversational decision aids, such as chatbots placed next to regular listings, give decision makers a direct answer instead of a list of alternatives. Drawing on information foraging theory, we propose chatbot capture, the tendency of a high-scent conversational source to draw people in, hold their search within that source, and reduce their search of other available sources. We argue that state curiosity leads people to select the chatbot and increases IT mindfulness, and that IT mindfulness leads people to use the chatbot more deeply. Chatbot selection and depth of use, in turn, reduce search continuation, which lowers the rate of information gain. In an online experiment, 272 participants chose a flight using three travel agencies, one of which offered a chatbot. Participants in the curiosity condition were nearly twice as likely to use the chatbot as those in the control condition (62.3% vs. 33.3%, $p < .001$). State curiosity was positively related to IT mindfulness, and participants in the IT mindfulness condition sent more requests to the chatbot. Chatbot selection and depth of use reduced search of the other agencies, and less search continuation was associated with a lower rate of information gain. The findings extend decision aid research to conversational decision support, show that states usually linked to better search can draw decision makers deeper into a single aid, and offer the rate of information gain as a metric for evaluating decision support.

## 1. Introduction

Decisions depend on the information that decision makers gather before they choose, and people rarely gather all of it: they search until an option seems good enough and then stop [1]. Supporting this search has long been a goal of decision support research, which shows that small delays change how decision makers search the web [2], that decision-making style and product knowledge shape the online purchase process [3], that the quantity and quality of information affect satisfaction with online purchase decisions [4], and that the decision to stop searching has a neural basis [5]. Information gathering is thus a core part of decision making, not a step before it.

Decision aids support this stage, and they also change it. Decision makers often use aids to reduce effort rather than to improve accuracy [6,7,8]. Recommendation agents reduce how much consumers search and change which alternatives they consider [9,10], shopping agents change how users perform online purchase tasks [11], the effects of recommendation agents on loyalty depend on consumers’ product knowledge and shopping experience [12], and biased recommendations change decision outcomes and decision effort without consumers noticing the bias [13]. In each case, the aid shapes which information the decision maker sees before choosing.

The newest decision aids are conversational. Airlines, travel agencies, and retailers now place chatbots next to their regular listings, where the chatbot acts as a decision aid that learns what a customer wants and recommends options in natural language [14]. Conversational systems also serve as decision support that lets people examine data and compare options through dialogue [15]. Unlike a recommendation agent or a comparison tool, which returns alternatives that the decision maker still has to compare, a chatbot returns an answer. When Google shows an AI-generated summary, users click on a traditional search result in 8% of visits, compared with 15% when no summary appears [16].

Such answers can replace information search rather than support it. Search based on large language models (LLMs) makes decisions faster, but users overrely on its answers when the model is wrong [17], and generative search reduces exploratory browsing and clicking [18]. Decision support research also shows that people come to rely on algorithms as they become familiar with them and trust them [19], that explanations of AI recommendations can raise trust in the AI and shift responsibility toward it [20], and that ambivalent attitudes shape how people use generative AI [21].

However, these studies examine a decision aid on its own: whether people use it, how much they rely on its advice, and how it changes their choices. In practice, a conversational aid sits next to other sources, such as the firm’s own listings or the offers of competing firms, and the decision maker must decide which source to consult, how deeply to use it, and whether to keep gathering information elsewhere. We know little about how these choices unfold when one of the sources is a conversational aid. This gap matters for decision support, because an aid that ends information gathering early can limit the information on which a decision rests.

We address this gap with information foraging theory [22]. People follow information scent, the cues that signal where useful information is, and decide how long to stay in one source, called a patch, before moving to another [22]. Decision support and information systems research has used the theory to explain search on web pages, websites, and online reviews [2,23,24,25], where the cue and the content are separate. In a conversational aid, the answer is both the cue and the content. We therefore propose that a chatbot can capture a decision maker, and we define chatbot capture as the tendency of a high-scent conversational source to draw people in, hold their search within that source, and reduce their search of other available sources.

We also examine who is most likely to be captured. Curiosity is a felt gap in knowledge that people want to close [26], and IT mindfulness is an active state of alertness and openness when using a system [27]. Both states are usually linked to more active search and system use [27,28], but we argue that they can draw decision makers into a chatbot: curious people may choose the source that promises to close their knowledge gap directly, and mindful users may keep refining their requests to it. We also predict that curiosity increases IT mindfulness and that less search of the other sources lowers the rate of information gain, the information people gain for the time they spend searching [22].

We test these predictions in an online experiment in which 272 participants chose a flight using three travel agencies, one of which offered a chatbot. The curiosity induction nearly doubled chatbot use (62.3% vs. 33.3% in the control condition). Curiosity was positively related to IT mindfulness, and the IT mindfulness induction increased the number of requests sent to the chatbot. Participants who used the chatbot, and those who sent it more requests, spent less of their search in the other agencies, and less search continuation was associated with a lower rate of information gain.

This research makes three contributions to decision support research. First, whereas prior research has studied decision aids that present alternatives, we show that a conversational aid, which presents an answer, changes how decision makers gather information across sources, and we explain this pattern as chatbot capture. Second, we add to research on reliance on AI decision support by showing that curiosity and IT mindfulness, states usually linked to better search, can draw decision makers deeper into a single aid. Third, we offer the rate of information gain as a metric for evaluating decision support that does not require a correct answer. For designers, the findings suggest evaluating conversational aids by how they shape information gathering, in addition to how quickly they answer. In Section 2, we develop our theory and hypotheses.

# 2. Theory and Hypotheses

## 2.1. Information Foraging and Chatbot Capture

Information foraging theory proposes that people seek information the way animals seek food [22,29]. Animals adapt their behavior to get the most energy for the time they spend [30]. In the same way, information foragers adapt their behavior to get the most valuable information for the time they spend [22]. The theory expresses this goal as a rate of gain, $R = G / (T_{\mathrm{B}} + T_{\mathrm{W}})$, where $G$ is the total information gained, $T_{\mathrm{B}}$ is the time spent moving between sources, and $T_{\mathrm{W}}$ is the time spent within sources [22]. We define the rate of information gain as the amount of information a person gains per unit of search time.

Two parts of the theory are central to our argument. The first is information scent. Information scent is a person’s perception of the value and cost of a source, based on the cues that the person sees before opening the source [22,31]. People choose the source whose cues promise the most value, and they follow strong scent more than weak scent [24,32]. The second is the patch model. Information often comes in clusters, called patches, such as a website, a results page, or a document collection [22]. Drawing on the marginal value theorem [33], the patch model predicts that a forager should leave a patch when the rate of gain within it falls below the average rate that the rest of the environment offers. Foragers can also invest time to enrich a patch, for example by filtering it, which raises the gain they expect from staying [22]. Decision support research shows that these mechanisms shape online search. Delays change how much people search within and between pages [2], and scent explains whether visitors reach their goals on a website [23].

We apply this lens to settings in which a chatbot, acting as a conversational decision aid, sits next to other sources of information. Each source is a patch. Most sources present their information as cues that the person must open, scan, and compare. A chatbot instead offers to do the search for the person and to return the answer in plain language. In foraging terms, it is a patch with very strong scent, because its cue is not a link or a title but a direct promise of the answer. We argue that this strong scent can produce chatbot capture, which we defined as the tendency of a high-scent conversational source to draw people in, hold their search within that source, and reduce their search of other available sources.

Information foraging theory describes search as a sequence of decisions. First, a person who needs information evaluates the available sources by their scent and selects one [22]. Second, the person decides how much effort to invest in the selected source, for example by enriching it [22]. Third, the person decides whether to continue searching other sources or to stop, by comparing the expected gain of staying with the expected gain of leaving [22,33]. Together, these decisions determine the rate of information gain. Figure 1 presents our process model, which applies this sequence to a setting with a chatbot. We propose that state curiosity shapes the first step, the selection of an information source, and that IT mindfulness shapes the second step, how deeply people use the source they selected. Information source selection and depth of source use, in turn, shape the third step, search continuation, which determines the rate of information gain. Because the chatbot is the high-scent source in this setting, we refer to the first two steps as chatbot selection and depth of chatbot use when we state our hypotheses. In the rest of this section, we develop a hypothesis for each link.

**Figure 1**

*Process Model*

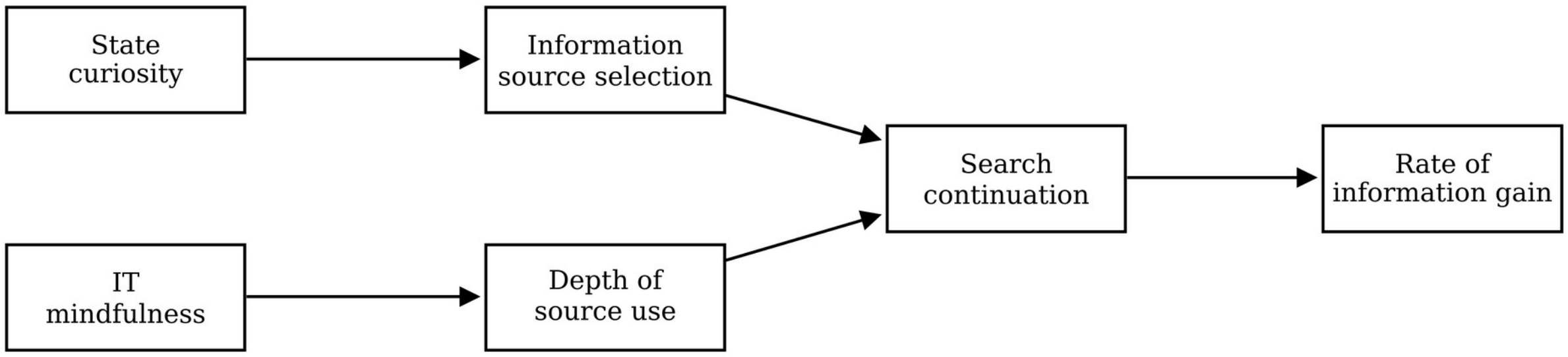

*Note.* The model shows the steps of foraging and the states that we propose shape them.

## 2.2. State Curiosity and Chatbot Selection

Curiosity is a felt gap between what a person knows and what the person wants to know [26]. It works like a drive. The gap feels unpleasant, and people act to close it [26,34]. State curiosity is the momentary form of this drive, and it rises when a situation makes a gap salient [26,28]. Curious people seek information even when the information has little practical value or brings negative outcomes [35,36]. Curiosity is also drawn to novel and uncertain stimuli [28,37]. In technology use, curiosity is part of the cognitive absorption that draws people into interaction with a system [38], and both system and user characteristics shape how absorbed people become in chatbots [39].

We argue that a chatbot is the source that most directly promises to close a curious person’s gap. Curiosity is tied to a specific gap, and curious people want the specific piece of information that closes it [26,35]. Sources that list information leave the person to close the gap by scanning and comparing. A chatbot, in contrast, lets the person ask about the exact gap and promises an exact answer. Information foraging theory predicts that people choose the source with the strongest scent [22,32]. For a curious person, the scent of a source that answers specific questions should be especially strong, because it matches the specific gap the person wants to close. A chatbot is also often the most novel source in the environment, and novelty attracts curious people [28,37]. Therefore, we propose the following hypothesis:

**H1:** *State curiosity increases the likelihood that people select the chatbot as an information source.*

## 2.3. State Curiosity and IT Mindfulness

Mindfulness is an active state in which a person draws novel distinctions, stays open to new information, and pays attention to the present context [40,41]. IT mindfulness applies this state to the use of a system. It has four dimensions: alertness to distinction, awareness of multiple perspectives, openness to novelty, and orientation in the present [27]. IT mindfulness differs from trait mindfulness, and it can be raised through manipulation [27]. Mindful users think about how a technology fits their task, rather than using it by habit [42,43].

We argue that state curiosity increases IT mindfulness. Work on mindfulness describes an orientation of curiosity and openness as one of its core components [44]. Curiosity directs attention to the information in front of the person, because that information may close the gap [26,28]. This attention matches the orientation in the present dimension of IT mindfulness [27]. Curiosity also draws people to novelty [34,37], which matches the openness to novelty dimension [27]. Because curiosity focuses attention on what is missing [26], curious people should also notice how the options and features in front of them differ, which matches the alertness to distinction dimension [27]. Therefore, we propose the following hypothesis:

**H2:** *State curiosity increases IT mindfulness.*

## 2.4. IT Mindfulness and Depth of Chatbot Use

Selecting a source and using it deeply are not the same. Prior work separates whether people use a system from how deeply they use it [45]. Deep structure use refers to using the features of a system that support the core of the task [45]. We define depth of chatbot use as how intensively a person uses the chatbot, which is reflected in how many requests the person makes to it. Each request can be seen as an effort to enrich the patch, because it asks the source for a better fit with the person’s needs [22].

We argue that IT mindfulness increases depth of chatbot use. IT mindfulness predicts more active forms of system use, such as trying to innovate with a system and deep structure use [27]. Mindful users notice what a system can do and look for new ways to use it for the task [42,43]. Mindful users are also alert to distinctions and attend to the task at hand [27,40]. When a chatbot’s answer does not fully match the person’s needs, a mindful user should notice the mismatch and refine the request rather than accept the first answer. Each refinement is a new request, which deepens the use of the chatbot. Therefore, we propose the following hypothesis:

**H3:** *IT mindfulness increases the depth of chatbot use.*

## 2.5. Chatbot Selection, Depth of Chatbot Use, and Search Continuation

We define search continuation as the extent to which a person keeps searching the other available sources. Information foraging theory predicts that a forager stays in a patch as long as the gain the forager expects from it is higher than the gain the forager expects from the rest of the environment [22,33]. The chatbot’s answer looks like the end of the search. It is specific, it is fluent, and it seems to come from a search of everything available. The scent of the other sources should therefore look weak in comparison. Research on decision aids supports this view. Recommendation agents reduce the number of alternatives people search [9,10], and shopping agents and biased recommendations change how consumers shop and decide online [11,13]. People often stop searching once they believe they have enough information [46], and they accept an option that looks good enough rather than search for the best one [1]. People also tend to accept automated advice and check it less than they should [47], and familiarity with algorithms increases reliance on them through trust [19]. LLM-based search makes decisions faster but leads users to overrely on its answers [17], and generative search reduces exploratory browsing [18]. Therefore, we propose the following hypothesis:

> **H4:** *Selecting the chatbot as an information source decreases search continuation.*

Depth of use should add to this effect. The patch model treats search time as a budget that is split between time within patches and time between patches [22]. Every minute spent in a conversation with the chatbot is a minute that is not spent in the other sources. More importantly, each request is an act of enrichment [22]. Each new answer renews the chatbot’s scent, so the gain the person expects from staying stays high. The rule for leaving a patch is based on this expected gain [22,33]. A person who keeps refining the request should therefore stay in the chatbot patch longer and leave it later. Therefore, we propose the following hypothesis:

**H5:** *Depth of chatbot use decreases search continuation.*

## 2.6. Search Continuation and the Rate of Information Gain

The final link in our model concerns what search continuation means for the rate of information gain. The patch model predicts that the overall rate of gain depends on how a forager divides time between patches [22,33]. Within a patch, gain usually shows diminishing returns. The first minutes give a lot, and later minutes give less [22,30]. A forager who stays too long in one patch therefore lowers the overall rate, and a forager who moves on to rich patches raises it [29,33].

Sources also differ in how much information they give for the time spent in them. A conversational source gives information one exchange at a time, and each exchange usually ends in a single answer or recommendation. A source that lists information shows many alternatives at once. Prior work shows that recommendation agents reduce the number of alternatives people consider [9] and that generative search reduces exploratory browsing [18]. These differences suggest that the gain within a chatbot patch is low and diminishes quickly. A person who continues to search the other sources should gain more information for the time spent searching. Therefore, we propose the following hypothesis:

**H6:** *Search continuation increases the rate of information gain.*

Figure 2 shows the research model that we test. The model has two paths that start with state curiosity and meet at search continuation. In the first path, state curiosity increases chatbot selection (H1), and chatbot selection reduces search continuation (H4). In the second path, state curiosity increases IT mindfulness (H2), IT mindfulness increases the depth of chatbot use (H3), and deeper chatbot use reduces search continuation (H5). Less search continuation, in turn, lowers the rate of information gain (H6). We test all six hypotheses in one online experiment, which we describe next.

**Figure 2**

*Research Model*

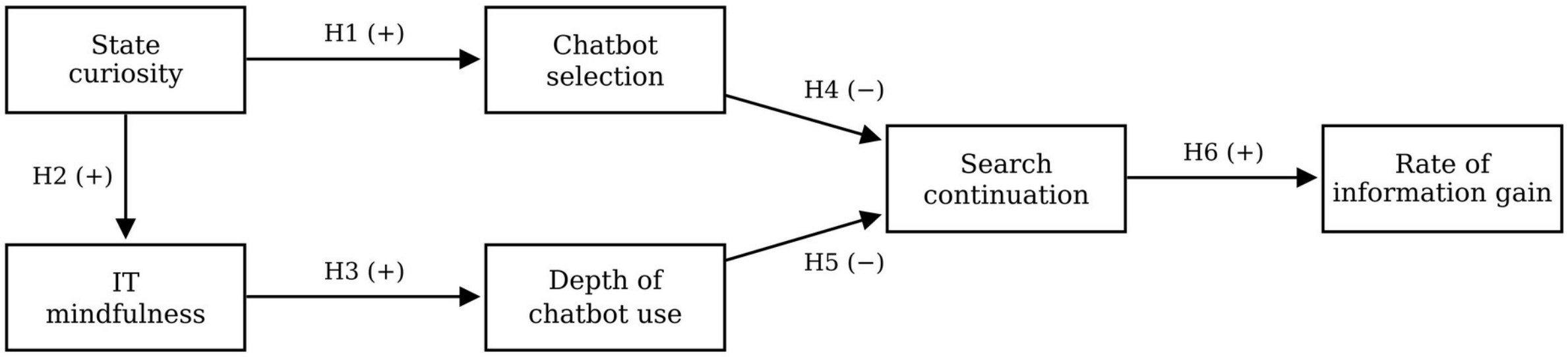

*Note.* + = positive relationship; − = negative relationship.

# 3. Method

## 3.1. Participants and Design

We recruited participants on Prolific [48] in August 2026. Participants received $5 for a study that took about 15 to 20 minutes. A total of 275 people completed the study. We removed one repeated submission from the same Prolific ID, keeping the first submission, and two participants whose action logs showed no search time or no flights seen. The final sample included 272 participants (self-reported gender: 55.1% female, 43.4% male, 0.4% other, and 1.1% preferred not to say; $M_{\text{age}} = 33.85$, $SD = 11.71$). Most participants held a bachelor’s degree or higher (82.4%), and most said they often or always book flights online themselves (76.1%).

The study used a between-subjects design with three conditions: control ($n = 81$), curiosity ($n = 106$), and IT mindfulness ($n = 85$). The experiment software assigned each participant to one of the three conditions with equal probability. The conditions did not differ in age, gender, education, travel frequency, or flight booking experience (all $p$s > .24).

## 3.2. Procedure

Participants first read the consent form and answered demographic questions. They then completed a practice task to learn the interface. The practice task had one travel agency with a chatbot and asked participants to find an affordable flight from New York (JFK) to Toronto (YYZ) with no more than one stop. Participants were told that their practice choice would not be recorded. Next, participants were randomly assigned to one of the three conditions and read the task instructions for their condition. They then completed the main flight search task, selected a flight, and confirmed their selection. Finally, participants completed the state curiosity scale and the IT mindfulness scale and returned to Prolific.

## 3.3. Flight Search Task

In the main task, participants helped a PhD student find the best flight to attend an academic conference in Toronto, Canada. The conference took place from June 25 to 28, 2026. The flight was from Lubbock, Texas (LBB) to Toronto (YYZ), with a flexible departure date from June 22 to 25 and a flexible return date of June 28 or 29. This gave eight possible pairs of dates.

Three travel agencies appeared side by side on the same page: SkySearch Travel, FlightFinder Pro, and TravelGenius. To see flights in an agency, participants selected a departure date and a return date in that agency. Each agency then showed one to four flights for that pair of dates. Each listing showed the airline, price, and flight times, and participants could open more details about a flight. Each agency had its own sorting options. SkySearch Travel could sort by price, duration, or stops, FlightFinder Pro could filter by best value or fastest, and TravelGenius could show recommended flights or sort by price. The flight data were identical across conditions.

Only TravelGenius offered a chatbot. The chatbot was scripted so that every participant who asked the same question received the same answer. If a participant had not selected dates in TravelGenius, the chatbot asked the participant to select dates first. If a prompt included the word “cheap,” the chatbot recommended an Allegiant flight for $396 and noted that it included only a personal item. If a prompt included “1 stop,” the chatbot recommended a United flight for $465 with one stop and two checked bags. In both cases, the chatbot also highlighted the recommended flight in the TravelGenius list. For any other prompt, the chatbot suggested asking for the cheapest flight or for flights with one stop. To choose a flight, participants clicked “Select” on a listing and confirmed their choice. The task instructions for each condition and a screenshot of the main task screen are available with the study data in Mendeley Data (see the data availability statement).

## 3.4. Conditions

The conditions differed only in the task instructions that participants read before the main task. In the *control condition*, participants were told to find a flight that met four mandatory criteria: a total price under $800, one stop or fewer, at least one checked bag, and a total travel time under six hours. They were also given a required procedure: sort flights by price, check each flight against the four criteria, select the first flight that met all four criteria, and not use the chatbot unless they could not find a qualifying flight on their own.

In the *curiosity condition*, participants were asked to approach the task with curiosity and a spirit of discovery. The instructions encouraged them to notice differences between options, to wonder what they might be missing, and to ask themselves questions such as “What else might I be missing?” The instructions also told participants to expect to feel uncertain and to let that uncertainty drive their exploration, because the goal was to discover the best option rather than the first adequate one. Participants in this condition did not receive flight criteria.

In the *IT mindfulness condition*, participants were told that the approach and strategy were up to them and were asked to think about what “best” means in this context. The instructions explained that there is no single correct way to use the system and that people use different approaches, such as sorting by price, duration, or stops, or exploring one or several platforms. Participants received four general criteria that they could weigh as they saw fit: a reasonable price, not too many stops, included luggage, and a reasonable total travel time. The full instructions are available in the same repository.

## 3.5. Measures

We measured state curiosity with nine items adapted from the state curiosity scale of Naylor [49]. The items referred to the flight search system (e.g., “I wanted to probe deeply into how the flight search system works”). Participants responded on a 7-point scale from 1 (*strongly disagree*) to 7 (*strongly agree*). We averaged the items ($\alpha = .92$).

We measured IT mindfulness with the ten-item scale of Thatcher et al. [27], adapted to the flight search system. The scale covers alertness to distinction (three items), awareness of multiple perspectives (two items), openness to novelty (two items), and orientation in the present (three items). An example item is “I like to investigate different ways of using the flight search system.” Participants used the same 7-point scale. We averaged the items ($\alpha = .92$; dimension $\alpha$s from .75 to .87). All items for both scales are available in the same repository.

The experiment recorded a time-stamped log of every action during the main task. We computed all behavioral measures from this log. We defined the search window as the time from the first search action (selecting dates, sorting, opening flight details, sending a prompt, or clicking “Select”) to the final “Select” click before the participant confirmed a flight ($M = 3.41$ minutes, $SD = 3.01$). We credited the time between two actions to the agency of the first action.

*Chatbot selection* was coded 1 if the participant sent at least one prompt to the chatbot and 0 otherwise. *Depth of chatbot use* was the number of prompts the participant sent to the chatbot. *Search continuation* was the share of the search window that the participant spent outside TravelGenius, the agency with the chatbot (1 − time in TravelGenius / search window). *Rate of information gain* was $R = G / T$, where $G$ is the number of distinct flight listings displayed to the participant (agency × pair of dates × flight) and $T$ is the search window in minutes [22]. $R$ is the number of flights seen per minute of search.

### 3.6. Measurement Validity

We tested the measurement model with a confirmatory factor analysis in which state curiosity was one factor and IT mindfulness was a second-order factor with four dimensions. The model fit was acceptable, $\chi^2(147) = 351.09$, CFI = .92, TLI = .91, RMSEA = .08, SRMR = .06. In a model with the two constructs as first-order factors, standardized loadings ranged from .61 to .84. Composite reliability was .92 for state curiosity and .89 for IT mindfulness, and the average variance extracted was .58 and .51, respectively [50]. The heterotrait-monotrait ratio between the two constructs was .79, which is below the .85 threshold [51].

### 3.7. Analytic Approach

We tested H1 and H3 with the experimental conditions. For H1, we compared the share of participants who used the chatbot in the curiosity condition and in the control condition with a chi-square test with continuity correction. For H3, we compared the number of prompts in the IT mindfulness condition and in the control condition with a Welch $t$-test. We tested H2, H4, H5, and H6 with ordinary least squares regressions with heteroskedasticity-consistent (HC3) standard errors [52]. We tested H5 among participants who used the chatbot ($n = 133$), because only they had a depth of chatbot use. Because the number of prompts and $R$ were right-skewed, we used the natural log of one plus the number of prompts and the natural log of $R$. We also estimated the indirect effect of the curiosity condition on the rate of information gain through chatbot selection and search continuation in a path model with 5,000 bootstrap samples [53], using lavaan [54]. We conducted all analyses in R.

# 4. Results

## 4.1. Descriptive Statistics

Table 1 reports the means, standard deviations, and correlations of the study variables. Of the 272 participants, 133 (48.9%) used the chatbot. Participants who used the chatbot sent between one and nine prompts ($M = 2.68$, $SD = 1.53$). On average, participants saw 12.97 flights during a search window of 3.41 minutes. Table 2 reports the same variables by condition.

**Table 1**

*Means, Standard Deviations, and Correlations*

| Variable | $M$ | $SD$ | 1 | 2 | 3 | 4 | 5 | 6 | 7 |
| --- | --- | --- | --- | --- | --- | --- | --- | --- | --- |
| 1. State curiosity | 5.56 | 1.08 | | | | | | | |
| 2. IT mindfulness | 5.57 | 0.96 | .72 | | | | | | |
| 3. Chatbot selection | 0.49 | 0.50 | .09 | −.05 | | | | | |
| 4. Depth of chatbot use | 1.31 | 1.71 | .11 | −.03 | .78 | | | | |
| 5. Search continuation | 0.58 | 0.28 | −.03 | .02 | −.65 | −.58 | | | |

| Variable | $M$ | $SD$ | 1 | 2 | 3 | 4 | 5 | 6 | 7 |
|---|---|---|---|---|---|---|---|---|---|
| 6. Flights seen ($G$) | 12.97 | 12.28 | −.15 | −.15 | .26 | .22 | −.15 | | |
| 7. Search time ($T$, minutes) | 3.41 | 3.01 | .10 | .06 | .51 | .55 | −.43 | .53 | |
| 8. Rate of information gain ($\log R$) | 1.46 | 0.94 | −.17 | −.15 | −.40 | −.42 | .44 | .19 | −.51 |

*Note.* $N = 272$. Chatbot selection is coded 1 = used the chatbot, 0 = did not use the chatbot. Depth of chatbot use is the number of prompts sent to the chatbot. Search continuation is the share of the search window spent outside TravelGenius. Correlations with $|r| \geq .12$ are significant at $p < .05$.

**Table 2**

*Means (and Standard Deviations) by Condition*

| Variable | Control ($n = 81$) | Curiosity ($n = 106$) | IT mindfulness ($n = 85$) |
|---|---|---|---|
| State curiosity | 5.40 (1.32) | 5.67 (0.98) | 5.58 (0.93) |
| IT mindfulness | 5.49 (0.97) | 5.64 (1.00) | 5.57 (0.90) |
| Chatbot selection (% used the chatbot) | 33.3% | 62.3% | 47.1% |
| Depth of chatbot use (prompts) | 0.77 (1.36) | 1.62 (1.63) | 1.44 (1.99) |
| Search continuation | 0.62 (0.26) | 0.55 (0.29) | 0.58 (0.29) |
| Flights seen ($G$) | 13.90 (11.53) | 14.26 (13.79) | 10.46 (10.63) |

| Variable | Control ($n = 81$) | Curiosity ($n = 106$) | IT mindfulness ($n = 85$) |
| --- | --- | --- | --- |
| Search time ($T$, minutes) | 3.47 (2.92) | 3.91 (3.56) | 2.73 (2.10) |
| Rate of information gain ($\log R$) | 1.53 (0.89) | 1.40 (0.94) | 1.45 (0.99) |

*Note.* $N = 272$.

## 4.2. Hypothesis Tests

H1 predicted that state curiosity increases the likelihood that people select the chatbot as an information source. In the curiosity condition, 62.3% of participants used the chatbot, compared with 33.3% in the control condition, $\chi^2(1, N = 187) = 14.24$, $p < .001$. In a logistic regression with the control condition as the reference group, the odds of using the chatbot were 3.30 times higher in the curiosity condition ($b = 1.19$, $z = 3.86$, $p < .001$, 95% CI for the odds ratio [1.80, 6.05]). H1 is supported.

H2 predicted that state curiosity increases IT mindfulness. State curiosity was positively related to IT mindfulness ($b = 0.64$, $SE = 0.05$, $t(270) = 12.44$, $p < .001$, 95% CI [0.54, 0.74]). H2 is supported.

H3 predicted that IT mindfulness increases the depth of chatbot use. Participants in the IT mindfulness condition sent more prompts to the chatbot ($M = 1.44$, $SD = 1.99$) than participants in the control condition ($M = 0.77$, $SD = 1.36$), $t(149.07) = 2.54$, $p = .012$. H3 is supported. Participants in the curiosity condition also sent more prompts than participants in the control condition ($M = 1.62$, $SD = 1.63$), $t(183.47) = 3.91$, $p < .001$.

H4 predicted that selecting the chatbot as an information source decreases search continuation. Participants who used the chatbot spent 39.4% of their search window outside TravelGenius, compared with 76.3% for participants who did not use the chatbot ($b = -0.37$, $SE = 0.03$, $t(270) = -14.28$, $p < .001$, 95% CI $[-0.42, -0.32]$). H4 is supported.

H5 predicted that depth of chatbot use decreases search continuation. Among participants who used the chatbot ($n = 133$), those who sent more prompts spent a smaller share of their search window outside TravelGenius ($b = -0.11$, $SE = 0.04$, $t(131) = -2.90$, $p = .004$, 95% CI $[-0.19, -0.04]$). H5 is supported.

H6 predicted that search continuation increases the rate of information gain. Search continuation was positively related to the log of $R$ ($b = 1.46$, $SE = 0.22$, $t(270) = 6.62$, $p < .001$, 95% CI $[1.03, 1.90]$). A 10-percentage-point increase in the share of the search window spent outside TravelGenius was associated with about 16% more flights seen per minute. H6 is supported.

Figure 3 shows these results on the research model. All six paths were significant and in the predicted direction.

**Figure 3**

*Results of the Hypothesis Tests*

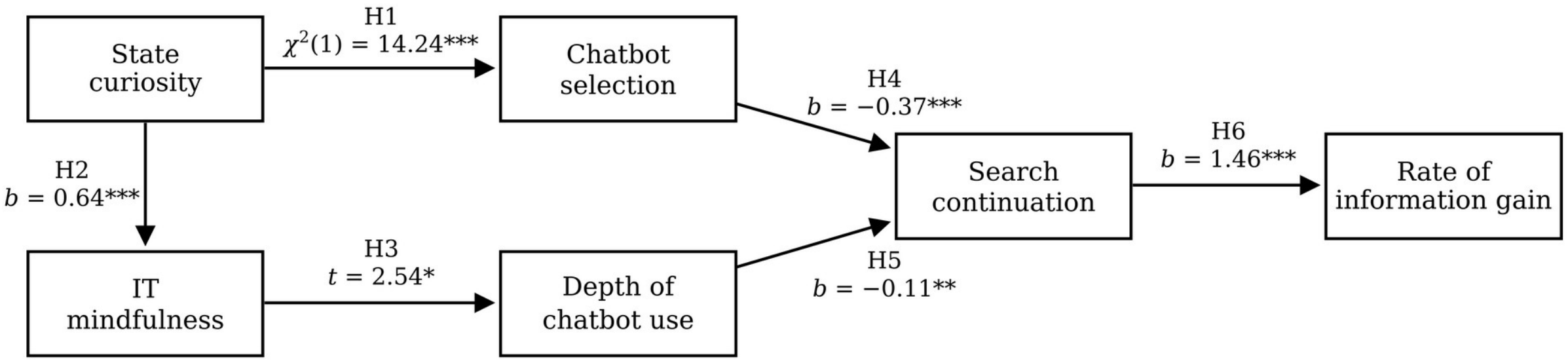

*Note.* H1 compares chatbot use in the curiosity and control conditions. H3 compares the number of prompts in the IT mindfulness and control conditions (Welch $t$-test). The other paths show

unstandardized regression coefficients. H5 was tested among chatbot users ($n = 133$). $^{*}p < .05$. $^{**}p < .01$. $^{***}p < .001$.

## 4.3. Indirect Effect of the Curiosity Condition

We also tested the chain from the curiosity manipulation to the rate of information gain in one path model, using participants in the curiosity and control conditions ($n = 187$). The curiosity condition increased chatbot use ($b = 0.29$, $p < .001$), chatbot use decreased search continuation ($b = -0.38$, $p < .001$), and search continuation increased the log of $R$ ($b = 1.11$, $p < .001$). The indirect effect of the curiosity condition on the log of $R$ through chatbot use and search continuation was negative and significant ($b = -0.12$, bootstrap $SE = 0.05$, 95% CI $[-0.22, -0.05]$).

## 4.4. Exploratory Analysis: Rate of Information Gain by Agency

Finally, we compared the rate of information gain within TravelGenius with the rate in the other two agencies. We made this comparison within the same participants, using those who spent time both in TravelGenius and in at least one other agency ($n = 213$). The median rate was 2.25 flights per minute in TravelGenius and 5.94 flights per minute in the other agencies, Wilcoxon $V = 2968$, $p < .001$. On average, the rate in TravelGenius was 38% of the rate in the other agencies (geometric mean ratio).

# 5. Discussion

This research asked how a conversational decision aid changes the way decision makers gather information when other sources are available, and who is most likely to be drawn into it. Our findings support each step of the process model in Figure 1. First, curiosity drew people to the chatbot. In the curiosity condition, 62.3% of participants used the chatbot, compared with 33.3% in the control condition. Second, curiosity was related to IT mindfulness, and IT mindfulness led people to use the chatbot more deeply. Third, people who used the chatbot, and those who used it more deeply, spent less of their search in the other sources. Fourth, less search continuation was associated with a lower rate of information gain. In fact, the rate of information gain inside the agency with the chatbot was only about 38% of the rate in the other agencies.

These findings fit our argument that a chatbot’s answer looks like the end of the search. Once people had an answer that seemed complete, they had less reason to check the other sources. Together, the results support our account of chatbot capture: a high-scent conversational source draws people in, holds their search within that source, and reduces their search of other available sources.

## 5.1. Contributions to Decision Support Research

This research makes three contributions to decision support research. First, it extends research on decision aids to conversational decision support. Decision aids such as recommendation agents reduce search effort and change which alternatives decision makers consider [9,10,13], shopping agents change how users perform online purchase tasks [11], and information foraging research in decision support has explained how people search web pages and websites [2,23]. In these settings, the cue and the content are separate. A link or a list promises information, and the decision maker must open it to get the information. A conversational aid is different, because its answer is both the cue and the content. Our findings suggest that this makes the chatbot a patch with very strong scent. Once people entered it, they spent most of their search there, even though the rate of information gain inside it was much lower than in the other sources. Chatbot capture gives decision support researchers a name and a process for this pattern.

This contribution also adds to work on when people stop gathering information. Prior work shows that people stop once they believe they have enough information [46], that people differ in how much they search [55], and that the decision to stop has a neural basis [5]. Our findings suggest that the design of the decision environment also shapes this decision. When a conversational aid sits next to other sources, its answer may create the belief that the search is complete early, and people stop searching the other sources.

Second, this research adds to work on reliance on AI decision support. This work has examined when people rely on algorithms [19], how explanations change reliance on AI recommendations [20], and how attitudes shape the use of generative AI [21]. Our findings point to another source of reliance: states of the decision maker that are usually linked to better search. Curiosity is often seen as a drive that leads people to explore [26,28], and IT mindfulness is often seen as a state that leads to more active and innovative use of a system [27]. In our study, both states led people deeper into one aid. Curious people chose the chatbot, and mindful people used it more deeply. This finding is in line with research showing that curiosity can lead people to seek information even when it does not serve them well [36]. It also shows that how deeply people use an aid matters beyond whether they use it at all. Each request enriches the patch [22], and each new answer may renew the chatbot’s scent and keep people in the patch longer. This view adds a process explanation to recent findings that LLM-based and generative search lead people to rely on AI answers and to explore less [17,18].

Third, this research offers the rate of information gain as a metric for evaluating decision support. Studies of AI-based decision aids often evaluate them by accuracy, speed, or reliance on correct and incorrect advice [17,20]. The rate of information gain captures a different aspect of support. It shows how much of the available information decision makers see for the time they spend. Because this metric does not require a correct answer to score against, researchers and designers can use it to evaluate decision support in decisions in which the best choice depends on personal preferences.

## 5.2. Implications for the Design and Evaluation of Decision Support

Our findings have implications for the design and evaluation of conversational decision support. Adding a chatbot next to regular listings changes how decision makers gather information. Decision makers who use the chatbot spend more of their search inside it and less in the other sources. Designers who want decision makers to compare options can build conversational aids that point outward. An aid can present several options in each answer, so that the answer works as a set to compare rather than as the end of the search. An aid can also state what it searched and what it did not, for example by noting that its answer covers only one provider’s listings, and it can link each answer to the full list of options.

Alongside completion and conversion rates, firms can evaluate their conversational aids by the share of search that decision makers spend beyond the aid and by the rate of information gain. Firms should also keep in mind that they can be held responsible for what their chatbots tell customers [56]. For decision makers, our findings suggest that the most engaged searchers, the curious and the mindful, are not protected from chatbot capture and may be the most likely to be captured. A simple habit, such as checking at least one other source after a chatbot answer, may help them see more of the available options.

## 5.3. Limitations and Future Research

This research has limitations that point to directions for future research. First, we used a scripted chatbot so that every participant who asked the same question received the same answer. This design gave us control over the information that the chatbot provided, but generative chatbots give answers that vary from person to person. Future research can test chatbot capture with generative chatbots and test whether features such as showing several options or citing other sources reduce it. Second, participants completed a single flight search task in an online experiment. Future research can examine chatbot capture in other decisions in which people search across sources, such as health information, financial products, and online shopping, and in the field, where people move between chatbots and other sources across repeated searches. Third, we measured state curiosity and IT mindfulness after the task, so participants’ reports may reflect their experience of the task as well as their state during it. Future research can measure these states during the task and can test which other individual states and traits make decision makers more or less likely to be captured.

## 6. Conclusion

Conversational decision aids now sit next to the regular listings of airlines, travel agencies, and retailers. This research shows that such an aid can capture a decision maker. Curiosity draws people to the chatbot, IT mindfulness leads them to use it more deeply, and both selection and depth reduce search of the other available sources. As a result, people see less information for the time they spend. Understanding chatbot capture can help researchers and designers build decision support that helps people gather information rather than ending their search early.

## Disclosures

**Declaration of competing interest:** The authors report there are no competing interests to declare.

**Funding:** This research did not receive any specific grant from funding agencies in the public, commercial, or not-for-profit sectors.

**Ethics approval:** The study was approved by the Texas Tech University Institutional Review Board (IRB2025-804), and all participants gave informed consent.

**Data availability statement:** The data, the analysis script, and the study materials (task instructions for each condition, a screenshot of the task interface, and all measurement items) that support the findings of this study are openly available in Mendeley Data at https://doi.org/10.17632/3dw6x9csky.3.

**CRediT authorship contribution statement:** Sahar Babaei: Conceptualization, Methodology, Software, Validation, Formal analysis, Investigation, Writing – original draft, Writing – review and editing, Visualization. Saeed Nosratabadi: Methodology, Software, Validation, Formal analysis, Writing – original draft, Writing – review and editing. Eric Walden: Conceptualization, Methodology, Writing – review and editing, Supervision.

## Declaration of generative AI and AI-assisted technologies in the manuscript preparation process

During the preparation of this work the authors used Claude Sonnet 5.5 (Anthropic) to assist with writing and editing. After using this tool, the authors reviewed and language edited the content as needed and take full responsibility for the content of the published article.